\documentclass[conference,10pt]{IEEEtran}
\usepackage{amsmath,amssymb,amsfonts}
\usepackage{mathtools}
\usepackage{graphicx}
\usepackage{tikz}
\usetikzlibrary{arrows.meta,positioning,calc}
\usepackage{cite}
\usepackage{booktabs}
\usepackage{array}
\usepackage{url}
\usepackage{bm}
\usepackage{placeins}
\usepackage{svg}
\usepackage{float} % For [H] float placement
\usepackage{subcaption}

\newcommand{\bfW}{\mathbf{W}}
\newcommand{\bfV}{\mathbf{V}}
\newcommand{\bfv}{\mathbf{v}}
\newcommand{\bfP}{\mathbf{P}}
\newcommand{\bfh}{\mathbf{h}}
\newcommand{\bfA}{\mathbf{A}}
\newcommand{\bfB}{\mathbf{B}}
\newcommand{\bfI}{\mathbf{I}}
\newcommand{\bfa}{\mathbf{a}}
\newcommand{\bfp}{\mathbf{p}}
\newcommand{\bfu}{\mathbf{u}}
\newcommand{\bfs}{\mathbf{s}}
\newcommand{\bfx}{\mathbf{x}}
\newcommand{\calU}{\mathcal{U}}
\newcommand{\calQ}{\mathcal{Q}}
\newcommand{\calM}{\mathcal{M}}
\newcommand{\calC}{\mathcal{C}}
\newcommand{\RR}{\mathbb{R}}
\newcommand{\CC}{\mathbb{C}}
\newcommand{\tr}{\mathrm{tr}}
\newcommand{\E}{\mathbb{E}}
\newcommand{\Ntot}{N_{\mathrm{tot}}}
\newcommand{\Pa}{\bfP_{\widehat{\bfA}}^{\perp}}

\begin{document}
%%%%%%%%%%%%%%%%%%%%%%%%%%%%%%%%%%%%%%%%%

\title{\fontsize{17}{20}\selectfont
Sensing-Assisted Adaptive Null Steering for Near-Field\\
Physical Layer Security with Distributed ELAAs}
\author{
    \IEEEauthorblockN{
        Marcos~Collares~Bina\IEEEauthorrefmark{1}\IEEEauthorrefmark{2}, 
        João~Martins\IEEEauthorrefmark{1}\IEEEauthorrefmark{2}, 
        João~Guerreiro\IEEEauthorrefmark{1}\IEEEauthorrefmark{3}, 
        Rui~Dinis\IEEEauthorrefmark{1}\IEEEauthorrefmark{3} and 
        Marco~Gomes\IEEEauthorrefmark{1}\IEEEauthorrefmark{2}
    }
    \relax 
    \IEEEauthorblockA{
        \IEEEauthorrefmark{1}Instituto de Telecomunicações, Portugal
    }
    \IEEEauthorblockA{
        \IEEEauthorrefmark{2}Department of Electrical and Computer Engineering, University of Coimbra, 3030-290 Coimbra, Portugal
    }
    \IEEEauthorblockA{
        \IEEEauthorrefmark{3}Faculty of Science and Technology, Universidade Nova de Lisboa, 2829-516 Caparica, Portugal
    }
}
\maketitle
%%%%%%%%%%%%%%%%%%%%%%%%%%%%%%%%%%%%%%%
%%%%%%%%%% ABSTRACT %%%%%%%%%%%%%%%%%%%
%%%%%%%%%%%%%%%%%%%%%%%%%%%%%%%%%%%%%%%
\begin{abstract}
Extremely large antenna arrays (ELAAs) operating in the near-field regime enable beamfocusing, where radiated energy concentrates at specific spatial locations rather than along angular directions alone. This capability is attractive for physical layer security (PLS), as signals can be spatially confined around legitimate users. However, focusing alone offers no guarantee against nearby eavesdroppers, which motivates the use of adaptive null steering (ANS) to actively suppress transmission at threatening locations. By providing position estimates of potential eavesdroppers, integrated sensing and communications (ISAC) enables the ANS precoder to place spatial nulls at these locations while preserving near-field focusing toward intended receivers.

This paper investigates sensing-assisted ANS for near-field PLS with coordinated distributed ELAAs. In contrast to deployments where adding panels also increases the total number of antenna elements, we compare four deployments under a fixed element budget $\Ntot$: single-panel $1\times128$, dual-panel $2\times64$ with opposite placement, dual-panel $2\times64$ with adjacent placement, and quad-panel $4\times32$. Under a spherical-wave line-of-sight model, a closed-form ANS precoder is derived through orthogonal projection onto the complement of the eavesdropper channel subspace, preserving unit effective gain toward legitimate users while enforcing nulls at sensed eavesdropper positions. Results indicate that distributed ELAAs improve near-field secrecy by reducing the required pre-normalization power and increasing the secrecy sum rate under the same total antenna and transmit-power budgets. We further examine the same architectures under bounded eavesdropper localization errors, using the same secrecy sum rate, eavesdropper leakage, and pre-normalization power metrics to quantify their sensitivity to sensing uncertainty.
\end{abstract}


%%%%%%%%%%%%%%%%%%%%%%%%%%%%%%%%%%
%%% INTRODUCTION %%%%%%%%%%%%%%%%%
%%%%%%%%%%%%%%%%%%%%%%%%%%%%%%%%%%

\section{Introduction}
\label{sec:intro}

Extremely large antenna arrays (ELAAs) represent a natural evolution of massive multiple-input multiple-output (MIMO) toward sixth-generation (6G) wireless systems~\cite{lu2022nearfield,lu2024_xlmimo_tutorial}. Their large physical apertures make the radiative near-field region relevant for many practical deployments, where conventional plane-wave approximations break down and channels depend on both direction and distance~\cite{liu2025_nfcomms_survey,wang2024_xlmimo_survey}. This spherical-wave propagation enables beamfocusing, concentrating radiated energy at specific spatial points rather than along angular directions alone~\cite{bjornson2021_nearfield_primer,zhang2022_beamfocusing}.

Near-field beamfocusing is attractive for physical layer security (PLS), as transmitted signals can be spatially confined around legitimate users~\cite{Zhang2024PLSNearField,AnayaLopez2022XLPLS}. However, focusing alone provides no secrecy guarantee: a nearby eavesdropper may still intercept significant signal power, especially when positioned near a legitimate focal region~\cite{wang2023_physlayer_nfwb,ferreira2024_nfpls}. This motivates adaptive null steering (ANS) designs that simultaneously preserve unit effective gain at legitimate users and enforce nulls at sensed eavesdropper locations~\cite{Guo2026NFsecureBeamfocusing,Zhang2026LowComplexityNFPLS,Huang2025IntelligentNFPLS}.

Integrated sensing and communications (ISAC) naturally supports this design by exploiting the large apertures of near-field systems for joint angle and range localization~\cite{Cong2024NearFieldISAC,Jiang2025NearFieldSensing,Su2024SensingAssistedEveEstimation}. This enables the estimation of terminal and potential eavesdropper positions without requiring eavesdroppers to participate in signaling. These estimates can then directly inform an ANS precoder, which places spatial nulls at threatening locations while maintaining near-field focusing toward legitimate users.

Beyond array size, system architecture may also play an important role. The same total element count can be distributed across multiple coordinated panels rather than concentrated in a single ELAA, as considered in recent cell-free extremely large-scale multiple-input multiple-output (XL-MIMO) and ELAA-based ISAC studies~\cite{lei2025_cellfree_xlmimo,gao2025_elaa_isac_bf}. Distributed panels observe users and eavesdroppers from diverse geometric perspectives, which can improve channel conditioning and null placement, consistent with projection-based secure precoding approaches~\cite{Jung2021DistributedNullSteeringPLS,Sawadogo2026ProjectionSecureCFMIMO}. However, existing near-field PLS studies predominantly consider single-panel deployments~\cite{Zhang2024PLSNearField,AnayaLopez2022XLPLS,Guo2026NFsecureBeamfocusing}, while the impact of distributing a fixed element budget across geometrically diverse coordinated panels remains largely unexplored. The central question is whether such distribution improves near-field secrecy relative to a single large aperture, and under what geometric conditions.

We address this question through a compact comparison under identical element budgets, considering a representative multiuser scenario under both perfect sensing and bounded eavesdropper localization errors. The main contributions of this paper are summarized as follows:

\begin{itemize}
    \item A sensing-assisted near-field PLS framework with fixed budget $\Ntot$, enabling fair comparison among single-panel, dual-panel with opposite placement, dual-panel with adjacent placement, and quad-panel coordinated ELAA deployments.

    \item A closed-form ANS precoder derived via projection onto the orthogonal complement of the sensed eavesdropper channel subspace, simultaneously preserving unit effective gain at legitimate users and placing spatial nulls at the estimated eavesdropper locations.

    \item Evaluation of the four architectures using the same secrecy sum rate, maximum eavesdropper leakage, and required pre-normalization power metrics under perfect sensing and under localization uncertainty, allowing their sensing-error tolerance to be compared directly.
\end{itemize}

The remainder of this paper is organized as follows. Section~\ref{sec:model} presents the system model and secrecy metrics. Section~\ref{sec:ans} derives the sensing-assisted ANS precoder. Section~\ref{sec:results} presents the numerical results, and Section~\ref{sec:conclusion} concludes the paper.

\textit{Notation}: Scalars are denoted by italic letters, vectors by bold lowercase letters, and matrices by bold uppercase letters. The Hermitian transpose is denoted by $(\cdot)^H$, the Euclidean norm by $\|\cdot\|$, the trace by $\tr(\cdot)$, the expectation operator by $\E[\cdot]$, and $[x]^+=\max(x,0)$. The identity matrix of dimension $n$ is denoted by $\bfI_n$. The set of legitimate users is denoted by $\calU=\{u_1,\ldots,u_L\}$, while the set of eavesdroppers is denoted by $\calQ=\{e_1,\ldots,e_K\}$. A generic terminal is denoted by $\upsilon\in\calU\cup\calQ$, with position $\bfp^{(\upsilon)}$.
%%%%%%%%%%%%%%%%%%%%%%%%%%%%%%%%%%%%%%%%%%%%%%%%
%%%%% SYSTEM MODEL %%%%%%%%%%%%%%%%%%%%%%%%%%%%%%
%%%%%%%%%%%%%%%%%%%%%%%%%%%%%%%%%%%%%%%%%%%%%%%%
\section{System Model}
\label{sec:model}

This section describes the fixed-budget distributed ELAA architectures, terminal notation, line-of-sight spherical-wave near-field channel, downlink signal model, and secrecy metrics.

%%%%%%%%%%%%%%%%%%%%%%%%%%%%%%%%%%
\subsection{Distributed ELAA Architectures}
%%%%%%%%%%%%%%%%%%%%%%%%%%%%%%%%%%
Consider an indoor downlink scenario where a central processing unit (CPU) coordinates $M_{\rm a}$ ELAAs. The total antenna element count is fixed at $\Ntot$, and the compared deployments are
\begin{equation}
\label{eq:architectures}
\begin{aligned}
\calC=\{&1{\times}\Ntot,\;2{\times}(\Ntot/2)_{\rm opp},\\
        &2{\times}(\Ntot/2)_{\rm adj},\;4{\times}(\Ntot/4)\}.
\end{aligned}
\end{equation}

The subscripts ${\rm opp}$ and ${\rm adj}$ denote two-panel deployments with opposite and adjacent ELAA placement, respectively. For $M_{\rm a}\in\{1,2,4\}$ active ELAAs, each panel contains $N_m = \Ntot / M_{\rm a}$ elements, such that $\sum_{m=1}^{M_{\rm a}} N_m = \Ntot$. All deployments share the same carrier frequency $f_c$, inter-element spacing $d_s=\lambda/2$, transmit power $P_{\rm tx}$, and terminal geometry, where $\lambda=c/f_c$. Performance differences therefore stem purely from spatial distribution of elements.

Let $\bfa_{m,n}\in\RR^3$ denote the position of element $n$ at ELAA $m$, and let $\calM$ denote the set of active ELAAs with $|\calM|=M_{\rm a}$. Terminal sets are denoted by $\calU=\{u_1,\ldots,u_L\}$ and $\calQ=\{e_1,\ldots,e_K\}$, corresponding to $L$ legitimate users and $K$ eavesdroppers, respectively. A generic terminal $\upsilon\in\calU\cup\calQ$ has position $\bfp^{(\upsilon)}=[x^{(\upsilon)},y^{(\upsilon)},z^{(\upsilon)}]^T$, avoiding the use of $x$ as a terminal index and preventing coordinate ambiguity.

\begin{figure}[t]
\centering
\resizebox{\columnwidth}{!}{
\begin{tikzpicture}[scale=0.9, every node/.style={font=\footnotesize}]

    % Room
    \draw[line width=0.9pt] (0,0) rectangle (8,5);

    % ELAAs (larger panels)
    \draw[line width=1.2pt] (-0.35,1.2) rectangle (0,3.8);     % ELAA 1
    \draw[line width=1.2pt] (8,1.2) rectangle (8.35,3.8);      % ELAA 2
    \draw[line width=1.2pt] (1.8,-0.35) rectangle (6.2,0);     % ELAA 3
    \draw[line width=1.2pt] (1.8,5) rectangle (6.2,5.35);      % ELAA 4

    % Small antenna elements inside ELAAs
    \foreach \y in {1.38,1.78,2.18,2.58,2.98,3.38} {
        \fill (-0.28,\y) rectangle (-0.10,\y+0.12);
        \fill (8.10,\y) rectangle (8.28,\y+0.12);
    }

    \foreach \x in {2.05,2.65,3.25,3.85,4.45,5.05,5.65} {
        \fill (\x,-0.27) rectangle (\x+0.18,-0.09);
        \fill (\x,5.08) rectangle (\x+0.18,5.26);
    }

    % ELAA labels
    \node[rotate=90] at (-0.72,2.5) {ELAA 1};
    \node[rotate=90] at (8.72,2.5) {ELAA 2};
    \node at (4,-0.70) {ELAA 3};
    \node at (4,5.72) {ELAA 4};

    % CPU box moved upward
    \draw[line width=0.9pt] (3.30,5.95) rectangle (4.70,6.45);
    \node at (4,6.20) {CPU};

    % Dashed connections from CPU to ELAAs, routed outside the room
    % ELAA 4
    \draw[dashed] (4,5.95) -- (4,5.35);

    % ELAA 1
    \draw[dashed] (4,5.95) -- (4,5.55) -- (-0.95,5.55) -- (-0.95,2.5) -- (-0.35,2.5);

    % ELAA 2
    \draw[dashed] (4,5.95) -- (4,5.55) -- (8.95,5.55) -- (8.95,2.5) -- (8.35,2.5);

    % ELAA 3
    \draw[dashed] (4,5.95) -- (8.95,5.95) -- (8.95,-0.50) -- (4,-0.50) -- (4,-0.35);

    % Users
    \draw[line width=0.9pt] (2.2,3.7) circle (0.12);
    \draw[line width=0.9pt] (3.0,1.5) circle (0.12);
    \draw[line width=0.9pt] (5.0,3.62) circle (0.12);
    \draw[line width=0.9pt] (5.9,1.8) circle (0.12);

    \node[above right] at (2.2,3.7) {$u_1$};
    \node[below left]  at (3.0,1.5) {$u_2$};
    \node at (5.18,4.00) {$u_3$};
    \node[below right] at (5.9,1.8) {$u_4$};

    % Eavesdroppers (crosses)
    \draw[line width=0.9pt] (4.0,3.0) ++(-0.12,-0.12) -- ++(0.24,0.24);
    \draw[line width=0.9pt] (4.0,3.0) ++(-0.12,0.12) -- ++(0.24,-0.24);

    \draw[line width=0.9pt] (4.7,2.2) ++(-0.12,-0.12) -- ++(0.24,0.24);
    \draw[line width=0.9pt] (4.7,2.2) ++(-0.12,0.12) -- ++(0.24,-0.24);

    \node[above right] at (4.0,3.0) {$e_1$};
    \node[below right] at (4.7,2.2) {$e_2$};

    % Sensing box and arrows to both nulls
    \node[draw, rounded corners=2pt, fill=white, inner sep=2pt] (sensebox) at (7.45,4.35) {sensing};

    \draw[->, line width=0.9pt] (sensebox.west) -- (4.08,3.02);
    \draw[->, line width=0.9pt] (sensebox.south west) -- (4.78,2.28);

    % Null labels shifted left
    \node at (3.55,3.24) {null};
    \node at (4.28,2.36) {null};

    % Global channel block shifted right
    \draw[line width=0.9pt] (9.3,1.4) rectangle (11.4,3.6);
    \node at (10.35,3.15) {$\bfh^{(\upsilon)}$};
    \node at (10.35,2.7) {global channel};
    \node at (10.35,2.05) {$[(\bfh_m^{(\upsilon)})^T]_{m\in\calM}^{T}$};

    \draw[->, line width=0.9pt] (8.35,2.5) -- (9.3,2.5);

    % Internal title and bottom note
    \node at (4,4.65) {Indoor distributed near-field ELAA deployment};
    \node at (4,-1.05) {Fixed total budget: $\Ntot$ elements};

\end{tikzpicture}
}
    \caption{Sensing-assisted distributed near-field ELAA system model. The CPU coordinates one, two, or four ELAAs under a fixed total element budget $\Ntot$. Sensing provides eavesdropper position estimates for ANS precoder design.}
    \label{fig:geometry}
\end{figure}
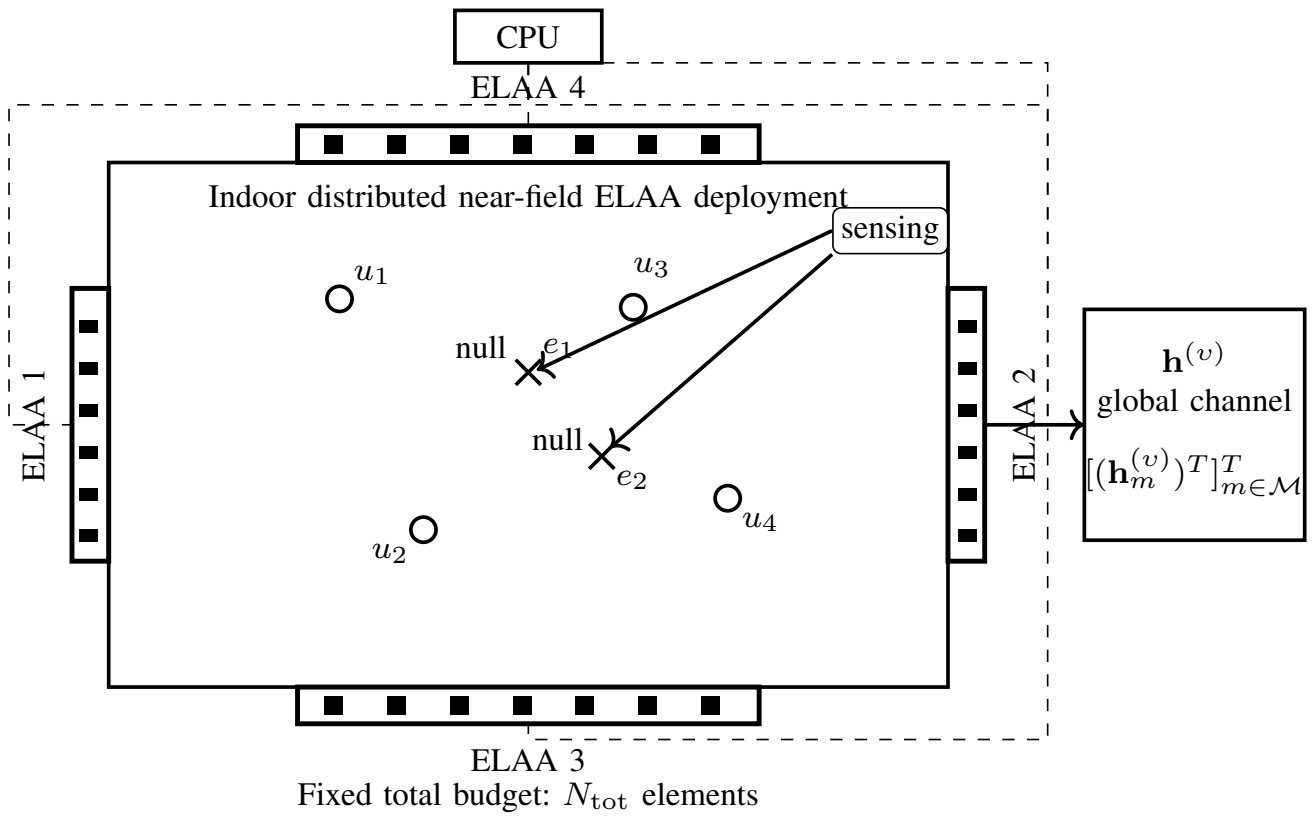

%%%%%%%%%%%%%%%%%%%%%%%%%%%
\subsection{Near-Field Channel Model}
%%%%%%%%%%%%%%%%%%%%%%%%%%%
ELAA physical apertures can be large relative to propagation distances, requiring a spherical-wave channel model rather than the conventional plane-wave approximation~\cite{lu2022nearfield,lu2024_xlmimo_tutorial}. For each panel, the radiative near-field region is characterized by the Fraunhofer distance $d_{{\rm F},m}=2D_m^2/\lambda$, where $D_m$ is the largest physical dimension of ELAA $m$. This model preserves distance-dependent phase and amplitude variations across the array aperture, which are essential for near-field focusing and spatial nulling~\cite{bjornson2021_nearfield_primer,zhang2022_beamfocusing}.

For terminal $\upsilon$ and element $n$ of ELAA $m$, the propagation distance is
\begin{equation}
\label{eq:distance}
    d_{m,n}^{(\upsilon)}
    =
    \left\|
    \bfp^{(\upsilon)}-\bfa_{m,n}
    \right\|,
\end{equation}
where $\bfp^{(\upsilon)}$ denotes the actual terminal position. For each eavesdropper $e_k$, the sensing stage provides the estimated position
\begin{equation}
\label{eq:position_uncertainty}
\begin{aligned}
\widehat{\bfp}^{(e_k)}
&=
\bfp^{(e_k)}+\Delta\bfp_k,\\
\Delta\bfp_k
&=
[\Delta x_k,\Delta y_k,0]^T,
\qquad
\Delta x_k^2+\Delta y_k^2\leq\rho^2,
\end{aligned}
\end{equation}
where $\rho$ is the localization-error radius and the terminal height is assumed known. Hence, $\rho=0$ corresponds to perfect sensing, whereas $\rho>0$ models imperfect eavesdropper localization. The actual positions determine the physical propagation channels, while the estimated positions are used by the sensing-assisted precoder design.

The line-of-sight near-field channel coefficient is
\begin{equation}
\label{eq:channel_coeff}
   h_{m,n}^{(\upsilon)}=
\frac{e^{-j\frac{2\pi}{\lambda}d_{m,n}^{(\upsilon)}}}
{d_{m,n}^{(\upsilon)}}.
\end{equation}
The local channel vector from ELAA $m$ to terminal $\upsilon$ is
\begin{equation}
\label{eq:local_channel}
    \bfh_m^{(\upsilon)}=
    \left[h_{m,1}^{(\upsilon)},\ldots,h_{m,N_m}^{(\upsilon)}\right]^T
    \in\CC^{N_m\times1},
\end{equation}
and the global channel concatenates all local vectors:
\begin{equation}
\label{eq:global_channel}
    \bfh^{(\upsilon)}=
    \left[(\bfh_m^{(\upsilon)})^T\right]_{m\in\calM}^{T}
    \in\CC^{\Ntot\times1}.
\end{equation}

The legitimate-user and actual eavesdropper channel matrices are defined as
\begin{equation}
\label{eq:channel_matrices}
\begin{aligned}
\bfB &= \left[\bfh^{(u_1)},\ldots,\bfh^{(u_L)}\right]
      \in\CC^{\Ntot\times L},\\
\bfA &= \left[\bfh^{(e_1)},\ldots,\bfh^{(e_K)}\right]
      \in\CC^{\Ntot\times K}.
\end{aligned}
\end{equation}
Matrix $\bfB$ defines the useful communication subspace, while $\bfA$ represents the actual eavesdropper channel subspace. Based on the sensed positions in~\eqref{eq:position_uncertainty}, the corresponding estimated channels are denoted by
$\widehat{\bfh}^{(e_k)}=\bfh(\widehat{\bfp}^{(e_k)})$ and collected in
\begin{equation}
\label{eq:estimated_eve_matrix}
\widehat{\bfA}
=
\left[
\widehat{\bfh}^{(e_1)},\ldots,
\widehat{\bfh}^{(e_K)}
\right].
\end{equation}

%%%%%%%%%%%%%%%%%%%%%%%%%%%%%%%%%%%%%%
\subsection{Signal Model and Metrics}
%%%%%%%%%%%%%%%%%%%%%%%%%%%%%%%%%%%%%%
Let $\bfV\in\CC^{\Ntot\times L}$ be the normalized precoding matrix and $\bfs\in\CC^{L}$ the data vector with $\E[\bfs\bfs^H]=\bfI_L$. The transmitted signal is
\begin{equation}
\label{eq:tx_signal}
    \bfx=\sqrt{P_{\rm tx}}\,\bfV\bfs,
    \qquad
    \tr(\bfV\bfV^H)=1.
\end{equation}
Since $\bfV$ is the global precoder obtained after concatenating all active-panel channels, $P_{\rm tx}$ denotes the total coordinated downlink transmit power, not a per-ELAA power budget. If $\bfV_m$ denotes the block of $\bfV$ associated with ELAA $m$, then the power radiated by that panel is
\begin{equation}
\label{eq:panel_power}
    P_m=P_{\rm tx}\tr\left(\bfV_m\bfV_m^H\right),
    \qquad
    \sum_{m\in\calM}P_m=P_{\rm tx}.
\end{equation}
Thus, all architectures are compared under the same total element budget and the same total transmit-power budget, while the normalized global precoder distributes this power among the active ELAAs.

Received signals at legitimate user $u_\ell$ and eavesdropper $e_k$ are
\begin{equation}
\label{eq:rx_signals}
\begin{aligned}
y_{u_\ell}
&= \sqrt{P_{\rm tx}}(\bfh^{(u_\ell)})^H\bfV\bfs+n_{u_\ell},\\
y_{e_k}
&= \sqrt{P_{\rm tx}}(\bfh^{(e_k)})^H\bfV\bfs+n_{e_k},
\end{aligned}
\end{equation}
respectively, where $n_{u_\ell},n_{e_k}\sim\mathcal{CN}(0,\sigma^2)$. Letting $\bfv_\ell$ denote the $\ell$th column of $\bfV$, the signal-to-interference-plus-noise ratio (SINR) at user $u_\ell$ is
\begin{equation}
\label{eq:sinr_user}
\mathrm{SINR}_{u_\ell}=
\frac{P_{\rm tx}\left|\left(\bfh^{(u_\ell)}\right)^H\bfv_\ell\right|^2}
{P_{\rm tx}\sum_{i\neq\ell}\left|\left(\bfh^{(u_\ell)}\right)^H\bfv_i\right|^2
+\sigma^2}.
\end{equation}
The leakage SNR at eavesdropper $e_k$ and the reported worst-case leakage metric are
\begin{equation}
\label{eq:eavesdropper_snr}
\gamma_{e_k}
=
\frac{P_{\rm tx}}{\sigma^2}
\left\|
\left(\bfh^{(e_k)}\right)^H\bfV
\right\|_2^2
\end{equation}
and
\begin{equation}
\label{eq:eve_leakage}
\Gamma_e
=
10\log_{10}
\left(
\max_{e_k\in\calQ}
\gamma_{e_k}
\right).
\end{equation}

The secrecy rate of user $u_\ell$ and the secrecy sum rate are
\begin{equation}
\label{eq:secrecy_rate}
    R_{s,u_\ell}=\left[
    \log_2\left(1+\mathrm{SINR}_{u_\ell}\right)
    -\max_{e_k\in\calQ}\log_2\left(1+\gamma_{e_k}\right)
    \right]^+,
\end{equation}
\begin{equation}
\label{eq:secrecy_sumrate}
    R_s=\sum_{\ell=1}^{L}R_{s,u_\ell}.
\end{equation}

%%%%%%%%%%%%%%%%%%%%%%%%%%%%%%%%%%
%%%%%%%%%%% SENSING %%%%%%%%%%%%%%
%%%%%%%%%%%%%%%%%%%%%%%%%%%%%%%%%%
\section{Sensing-Assisted Adaptive Null Steering}
\label{sec:ans}

The sensing-assisted ANS design uses the estimated eavesdropper channel matrix
$\widehat{\bfA}$ defined from the sensed positions in~\eqref{eq:position_uncertainty}. Under perfect sensing, $\widehat{\bfA}=\bfA$ and the original ANS formulation is recovered. Under localization uncertainty, the same precoder is designed from $\widehat{\bfA}$, while leakage and secrecy performance are evaluated using the actual eavesdropper channels in $\bfA$.

The ANS precoder solves the minimum-norm constrained problem
\begin{equation}
\label{eq:ans_problem}
\begin{aligned}
\min_{\bfW}\quad & \|\bfW\|_F^2 \\
\mathrm{s.t.}\quad
& \widehat{\bfA}^{H}\bfW=\mathbf{0}_{K\times L},\\
& \bfB^H\bfW=\bfI_L.
\end{aligned}
\end{equation}
The first constraint suppresses transmission at the sensed eavesdropper locations; the second preserves unit effective gain toward legitimate users and eliminates inter-user interference in the effective channel. Among all feasible solutions, minimum-norm selects the precoder requiring the least power to satisfy both constraints simultaneously.

Define the orthogonal projector onto the complement of the sensed eavesdropper channel subspace as
\begin{equation}
\label{eq:projector}
    \Pa=
    \bfI_{\Ntot}
    -
    \widehat{\bfA}
    \left(
    \widehat{\bfA}^{H}\widehat{\bfA}
    \right)^{-1}
    \widehat{\bfA}^{H}.
\end{equation}
The closed-form ANS precoder is then
\begin{equation}
\label{eq:ans_precoder}
    \bfW^{\rm ANS}
    =
    \Pa\bfB
    \left(
    \bfB^H\Pa\bfB
    \right)^{-1}.
\end{equation}
This expression projects the legitimate-user channel matrix onto the subspace orthogonal to the sensed eavesdropper channels, then applies an inverse-based normalization over the projected legitimate-user Gram matrix to recover unit effective gain at each legitimate user. A necessary dimensional condition is $\Ntot \geq K+L$, while feasibility also requires $\bfB^H\Pa\bfB$ to be nonsingular, as in standard generalized inverse and constrained minimum-norm solutions~\cite{rao1971_generalized_inverse}. In the considered setup, this condition is satisfied with $\Ntot=128$ and $(L,K)=(8,4)$.

The required pre-normalization precoder power is
\begin{equation}
\label{eq:preq}
    P_{\rm req}
    =
    \tr\left(
    \bfW^{\rm ANS}
    (\bfW^{\rm ANS})^H
    \right).
\end{equation}
Throughout the results, $P_{\rm req}$ is reported as $10\log_{10}(P_{\rm req})$ in dB. It should be noted that this power is not the transmitted power, but the pre-normalization Frobenius-norm cost required to satisfy~\eqref{eq:ans_problem}.

For transmission under a common total power constraint, the normalized precoder is
\begin{equation}
\label{eq:normalized_precoder}
    \bfV^{\rm ANS}
    =
    \frac{\bfW^{\rm ANS}}
    {\sqrt{P_{\rm req}}}.
\end{equation}
While $\bfV^{\rm ANS}$ enables fair comparison under equal total radiated power, $P_{\rm req}$ serves as a geometric indicator: a lower value reflects better conditioning between the legitimate-user and sensed eavesdropper subspaces, meaning the architecture satisfies both focusing and nulling constraints with less amplification. Two architectures may transmit equal power yet differ substantially in how efficiently they meet the ANS constraints, and $P_{\rm req}$ captures that distinction directly.

The single-panel $1\times (N_{tot})$ architecture concentrates all elements in one large aperture, yielding high spatial resolution and sharp focal regions. However, when a legitimate user and an eavesdropper subtend similar angular-range signatures from that panel, their near-field channels can correlate strongly, increasing $P_{\rm req}$ and potentially reducing null depth. Distributed ELAA deployments reduce the individual aperture of each panel while exposing the role of panel placement: in the $2\times(\Ntot/2)$ case, opposite panels provide geometric diversity from facing walls, whereas adjacent panels observe the same terminals from perpendicular viewpoints. The $4\times(\Ntot/4)$ architecture further increases geometric diversity by distributing elements across all four walls. Simulation results in Section~\ref{sec:results} quantify both the nominal performance of these architectures and their sensitivity to eavesdropper localization errors.

%%%%%%%%%%%%%%%%%%%%%%%%%%%%%%%%%%
%%%%% NUMERICAL RESULTS %%%%%%%%%%
%%%%%%%%%%%%%%%%%%%%%%%%%%%%%%%%%%
\section{Numerical Results}
\label{sec:results}

We evaluate the four deployments in two steps. First, the original fixed
geometry is retained as a perfect-sensing reference, allowing the
architectural effect of distributing the same antenna budget to be isolated.
We then evaluate the same architectures under eavesdropper localization
errors using the same ANS formulation and performance metrics.

%%%%%%%%%%%%%%%%%%%%%%%%%%%%%%%%%%
\subsection{Simulation Setup}
%%%%%%%%%%%%%%%%%%%%%%%%%%%%%%%%%%
Consider a rectangular indoor room of dimensions $5\times5\times3$~m.
The carrier frequency is $f_c=28$~GHz with inter-element spacing
$d_s=\lambda/2$. The noise variance is normalized as $\sigma^2=1$, and the
transmit SNR $P_{\rm tx}/\sigma^2$ is fixed at $20$~dB. Throughout the
simulations, $P_{\rm tx}$ is the total coordinated downlink transmit power
shared among the active ELAAs by the global precoder, and not a per-panel
power budget. The total element budget is $\Ntot=128$, distributed per
architecture as in~\eqref{eq:architectures}.

The retained perfect-sensing reference uses $L=8$ legitimate users and
$K=4$ eavesdroppers, corresponding to the denser scenario of the original
study. The terminal positions are listed in Table~\ref{tab:positions}. This
geometry places eavesdroppers close to legitimate users and therefore
directly stresses the ANS design.

\begin{table}[t]
\centering
\caption{Terminal positions for the retained reference scenario
($L=8,K=4$).}
\label{tab:positions}
\scriptsize
\setlength{\tabcolsep}{5pt}
\begin{tabular}{cccc}
\toprule
Terminal & $(x,y)$ [m] & Terminal & $(x,y)$ [m] \\
\midrule
$u_1$ & $(1.30,3.70)$ & $u_5$ & $(0.90,1.20)$ \\
$u_2$ & $(2.50,2.50)$ & $u_6$ & $(1.70,4.50)$ \\
$u_3$ & $(4.00,3.50)$ & $u_7$ & $(3.40,0.80)$ \\
$u_4$ & $(4.70,1.70)$ & $u_8$ & $(4.40,4.20)$ \\
$e_1$ & $(2.90,2.40)$ & $e_3$ & $(1.60,3.20)$ \\
$e_2$ & $(3.80,2.20)$ & $e_4$ & $(4.20,3.00)$ \\
\bottomrule
\end{tabular}
\end{table}

%%%%%%%%%%%%%%%%%%%%%%%%%%%%%%%%%%
\subsection{Perfect-Sensing Architecture Comparison}
%%%%%%%%%%%%%%%%%%%%%%%%%%%%%%%%%%
Table~\ref{tab:results} compares the four deployments under perfect sensing
in terms of the secrecy sum rate $R_s$ in~\eqref{eq:secrecy_sumrate}, the
maximum eavesdropper leakage metric $\Gamma_e$ in~\eqref{eq:eve_leakage},
and the required pre-normalization precoder power $P_{\rm req}$
in~\eqref{eq:preq}.

\begin{table}[t]
\centering
\caption{Perfect-sensing performance under fixed total element budget
$\Ntot=128$ for $L=8$ and $K=4$. Lower $\Gamma_e$ and $P_{\rm req}$
are better.}
\label{tab:results}
\scriptsize
\setlength{\tabcolsep}{4pt}
\begin{tabular}{lccc}
\toprule
Architecture & $R_s$ [b/s/Hz] & $\Gamma_e$ [dB] & $P_{\rm req}$ [dB] \\
\midrule
$1\times128$          & 56.4309 & -286.15 & -1.20 \\
$2\times64_{\rm opp}$ & 65.4009 & -288.93 & -4.59 \\
$2\times64_{\rm adj}$ & 61.0886 & -294.64 & -2.96 \\
$4\times32$           & 67.3329 & -286.73 & -5.32 \\
\bottomrule
\end{tabular}
\end{table}

\begin{figure*}[t]
    \centering
    \includegraphics[width=\linewidth]{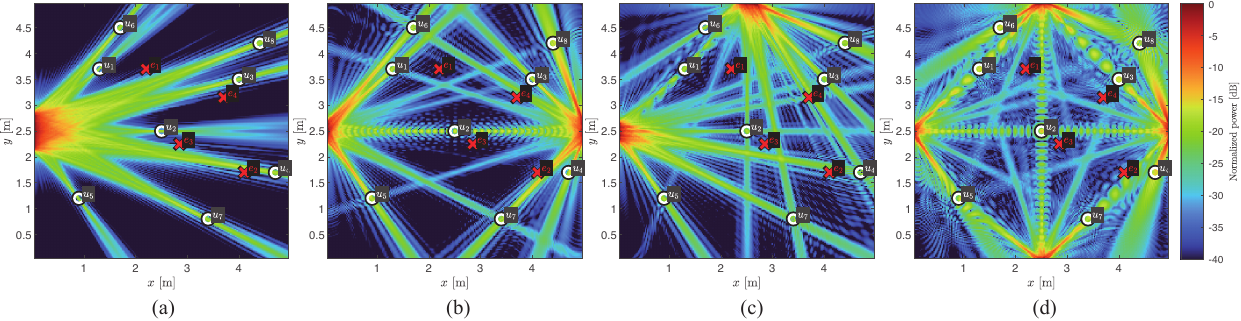}
    \caption{Normalized near-field spatial power maps under perfect sensing
    ($\rho=0$) for the retained reference scenario ($L=8,K=4$). The four
    panels compare the considered ELAA deployments under the same terminal
    geometry: (a)~$1\times128$; (b)~$2\times64_{\rm opp}$;
    (c)~$2\times64_{\rm adj}$; and (d)~$4\times32$. Circles denote
    legitimate users and crosses denote eavesdroppers. Under perfect
    sensing, the sensed and actual eavesdropper positions coincide.}
    \label{fig:maps_nominal}
\end{figure*}

For visual comparison, the received power over the horizontal plane
$z=1.5$~m is normalized according to
\begin{equation}
\label{eq:spatial_map}
P_{\rm map}(\bfp)=
\frac{\left\|\bfh(\bfp)^H\bfV^{\rm ANS}\right\|^2}
{\max_{\bfp'}\left\|\bfh(\bfp')^H\bfV^{\rm ANS}\right\|^2},
\end{equation}
where $\bfp=[x,y,1.5]^T$ spans the room grid and $\bfh(\bfp)$ is the global channel evaluated at grid point $\bfp$ following the same construction
as~\eqref{eq:global_channel}. Fig.~\ref{fig:maps_nominal} visually confirms the dual capability of the ANS precoder: high-power regions are concentrated around legitimate users, while deep nulls are formed at the eavesdropper
locations. The $\Gamma_e$ values in Table~\ref{tab:results}, all below
$-286$~dB, reflect the finite-precision numerical floor rather than
physically meaningful differences in residual leakage.

Across architectures, the primary distinctions therefore lie in $R_s$ and
$P_{\rm req}$. Distributed deployments achieve higher secrecy sum rates and
lower pre-normalization costs than the single-aperture $1\times128$ baseline
under the same total element and transmit-power budgets. In this reference
geometry, $4\times32$ provides the highest nominal secrecy sum rate and the
lowest $P_{\rm req}$, followed in secrecy rate by
$2\times64_{\rm opp}$, $2\times64_{\rm adj}$, and $1\times128$.
This nominal behavior provides the reference against which sensing-error
sensitivity is evaluated next.

%%%%%%%%%%%%%%%%%%%%%%%%%%%%%%%%%%
\subsection{Localization-Uncertainty Evaluation}
%%%%%%%%%%%%%%%%%%%%%%%%%%%%%%%%%%
To evaluate whether the nominal architectural ordering persists under
imperfect sensing, we additionally consider 1000 true terminal geometries
with the same $(L,K)=(8,4)$ configuration. Terminal coordinates are generated
inside $[0.30,4.70]^2$~m with a minimum separation of $0.30$~m. For each
geometry and eavesdropper, one normalized horizontal localization-error
direction is retained and its magnitude is scaled by $\rho$, such that
\begin{equation}
\widehat{\bfp}^{(e_k)}
=
\bfp^{(e_k)}
+
\rho\,\bm{u}_k,
\qquad
\|\bfu_k\|_2=1,
\end{equation}
where $\bfu_k$ denotes the fixed in-plane error direction. The same true
geometries and error directions are reused for all architectures and
localization-error magnitudes, providing paired comparisons. The evaluated
error magnitudes are
\[
\rho\in
\{0,0.1,0.2,0.5,1,2,5,10,20,30,50,100,200,300\}\ {\rm mm}.
\]

For each $\rho$, the ANS precoder is constructed from the sensed
eavesdropper positions $\widehat{\bfp}^{(e_k)}$, whereas $R_s$ and
$\Gamma_e$ are evaluated at the actual eavesdropper positions
$\bfp^{(e_k)}$. Thus, the same performance metrics used in the
perfect-sensing comparison are retained without modifying their definitions.

For architecture $a$, let $R_{s,a}^{(g)}(\rho)$ denote the secrecy
sum rate for geometry $g$. Its Monte Carlo average is
$\overline{R}_{s,a}(\rho)=N_{\rm scen}^{-1}
\sum_{g=1}^{N_{\rm scen}}R_{s,a}^{(g)}(\rho)$, with
$N_{\rm scen}=1000$. Likewise, $\Gamma_{95,a}(\rho)$ denotes the
95th percentile of the aggregate leakage metric $\Gamma_e$ across
the same geometries.
Two complementary localization-error radii are used:
\begin{equation}
\label{eq:robustness_radii}
\begin{aligned}
\rho_{\Gamma,95,a}
&=
\sup\!\left\{
\rho:
\Gamma_{95,a}(\rho')\leq0~{\rm dB},
\ \forall\rho'\leq\rho
\right\},\\
\rho_{R,90,a}
&=
\sup\!\left\{
\rho:
\frac{\overline R_{s,a}(\rho')}
{\overline R_{s,a}(0)}
\geq0.90,
\ \forall\rho'\leq\rho
\right\}.
\end{aligned}
\end{equation}
The first identifies the localization error at which the 95th-percentile
residual leakage crosses $0$~dB, whereas the second identifies a 10\%
reduction in average secrecy sum rate. Crossing points between adjacent
positive values of $\rho$ are obtained by interpolation in
$\log_{10}\rho$. The pre-normalization cost $P_{\rm req}$ is evaluated over
the same range but is not used as a standalone security-failure criterion.

\begin{figure}[t]
    \centering
    \includegraphics[width=\columnwidth]{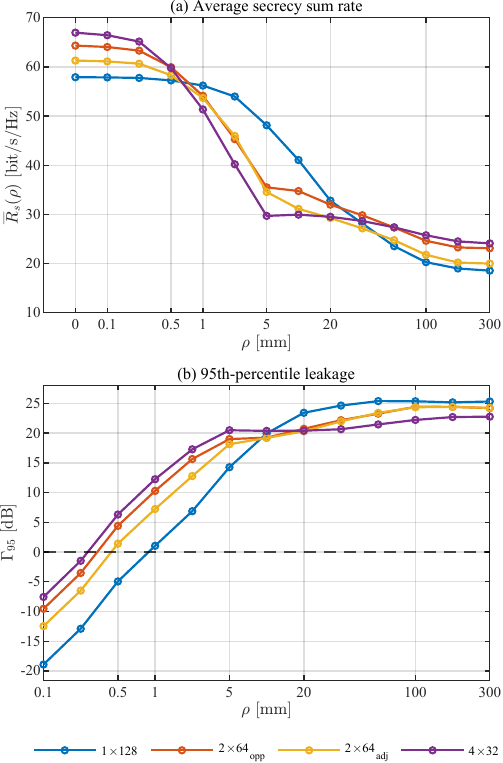}
    \caption{Impact of eavesdropper localization error on the four ELAA
    architectures using point-based ANS. The top panel shows the mean
    secrecy sum rate $\overline{R}_s(\rho)$, while the bottom panel shows
    the 95th-percentile leakage $\Gamma_{95}(\rho)$. The same 1000 terminal
    geometries and normalized error directions are reused across all
    architectures. The leakage plot omits $\rho=0$, for which the residual
    leakage is at the numerical floor.}
    \label{fig:sensing_error}
\end{figure}

\begin{table}[t]
\centering
\caption{Average nominal secrecy performance and localization-error tolerance
over 1000 geometries.}
\label{tab:sensing_robustness}
\scriptsize
\setlength{\tabcolsep}{4pt}
\begin{tabular}{lccc}
\toprule
Architecture &
$\overline R_s(0)$ &
$\rho_{R,90}$ &
$\rho_{\Gamma,95}$ \\
&
[b/s/Hz] &
[mm] &
[mm] \\
\midrule
$1\times128$          & 57.918 & 2.678 & 0.886 \\
$2\times64_{\rm opp}$ & 64.349 & 0.638 & 0.300 \\
$2\times64_{\rm adj}$ & 61.307 & 0.802 & 0.425 \\
$4\times32$           & 66.978 & 0.459 & 0.238 \\
\bottomrule
\end{tabular}
\end{table}

Fig.~\ref{fig:sensing_error} reveals a clear trade-off between nominal
secrecy performance and localization-error tolerance. Under perfect sensing,
the average secrecy sum rate follows the ordering
$4\times32>2\times64_{\rm opp}>2\times64_{\rm adj}>1\times128$, with
$4\times32$ reaching $66.978$~bit/s/Hz. However, the localization-error
tolerance follows the opposite overall tendency.

As summarized in Table~\ref{tab:sensing_robustness}, the
$1\times128$ architecture exhibits the largest tolerance under both adopted
criteria. For the 95th-percentile leakage criterion, the crossing radii are
$0.886$, $0.425$, $0.300$, and $0.238$~mm for $1\times128$,
$2\times64_{\rm adj}$, $2\times64_{\rm opp}$, and $4\times32$,
respectively. The same robustness ordering,
$1\times128>2\times64_{\rm adj}>2\times64_{\rm opp}>4\times32$,
is preserved when the leakage threshold is varied from $-10$ to
$10$~dB.

The secrecy-rate criterion leads to the same interpretation.
The corresponding $\rho_{R,90}$ values are $2.678$, $0.802$, $0.638$,
and $0.459$~mm for $1\times128$, $2\times64_{\rm adj}$,
$2\times64_{\rm opp}$, and $4\times32$, respectively. Hence, the
architecture providing the highest nominal secrecy performance is not the
one providing the largest tolerance to sensing errors. In particular, the
more distributed $4\times32$ deployment provides the highest nominal
secrecy rate but also exhibits the fastest degradation as the sensed
eavesdropper positions depart from their actual locations.

The pre-normalization cost varies only slightly with localization error,
particularly for the distributed deployments. This indicates that the
observed secrecy degradation is primarily associated with spatial
misalignment between the imposed nulls and the actual eavesdropper
positions, rather than with a substantial increase in the ANS precoding
cost.

Finally, distributing a fixed element budget across more panels reduces the
aperture of each individual panel and consequently its Fraunhofer distance
$d_{{\rm F},m}=2D_m^2/\lambda$. Some terminals may therefore lie beyond
the panel-wise Fraunhofer distance for the smaller panels. The exact
spherical-wave model is retained for all links, so neither the nominal nor
the localization-error analysis relies on a common far-field or near-field
approximation across the four deployments.

%%%%%%%%%%%%%%%%%%%%%%%%%%%%%%%%%%%%%%%%%%%%%%%
%%%%%%%% CONCLUSION %%%%%%%%%%%%%%%%%%%%%%%%%%
%%%%%%%%%%%%%%%%%%%%%%%%%%%%%%%%%%%%%%%%%%%%%
\section{Conclusion}
\label{sec:conclusion}
This paper investigates sensing-assisted ANS for near-field PLS with coordinated distributed ELAAs under a fixed total element budget of $\Ntot=128$. The original projection-based precoder and performance metrics are retained so that the effect of antenna distribution can be compared consistently under both perfect and imperfect eavesdropper localization. Under perfect sensing, the retained $L=8$, $K=4$ reference scenario confirms that distributed deployments achieve higher secrecy sum rate and lower pre-normalization power than the single-aperture baseline, with $4\times32$ providing the strongest nominal result in this geometry. The localization-error study then evaluates how rapidly each architecture departs from that nominal operating point using the same secrecy, leakage, and pre-normalization power definitions.

% TODO: replace the previous sentence with the measured robustness ordering after the Monte Carlo rerun, including the numerical $\rho_{\Gamma}$ and $\rho_R$ values. Do not claim a most robust architecture before those results are recomputed with the original leakage definition.

Future work may extend the framework to per-panel power constraints, multipath-aware channels, and artificial-noise-aided protection against non-cooperative eavesdroppers.

%\FloatBarrier
\bibliographystyle{IEEEtran}
\bibliography{ref}

\end{document}